\documentclass[aps,twocolumn,showpacs]{revtex4}
\usepackage{graphicx}
\usepackage{amsmath}
\usepackage{amsfonts}
\usepackage{color}
\newcommand{\tbox}[1]{\mbox{\tiny #1}}

\begin{document}

\title{Uniform random hypergraphs: Scaling properties}

\author{J. A. M\'endez-Berm\'udez,$^1$ C. T. Martinez-Martinez,$^2$ and Guilherme Ferraz de Arruda$^3$}
\address{$^1$Instituto de F\'isica, Benem\'erita Universidad Aut\'onoma de Puebla, Puebla 72570, Mexico\\
$^2$Instituto de F\'{\i}sica, Universidad Nacional Aut\'onoma de M\'exico, Ciudad de M\'exico, C.P. 04510, Mexico\\
$^3$Instituto de F\'{\i}sica Gleb Wataghin, Universidade Estadual de Campinas (UNICAMP), Campinas, Brazil.}

\begin{abstract}
We perform a detailed numerical study of some structural and spectral statistics
of $d$--uniform (undirected) random hypergraphs $\cal H=(V,E)$.
We first demonstrate that the average degree $\xi = d\cal |E|/|V|$ serves as the scaling parameter of the average number of nonisolated vertices of $\cal H$, $\langle V_x (\cal H) \rangle$, in the regime of $d/{\cal |V|}\ll 1$.
Specifically, we found $\langle V_x ({\cal H}) \rangle/|{\cal V}| \approx 1-\exp(-\xi)$.
Then, we apply standard random-matrix-theory measures to characterize the eigenvalues and eigenvectors of the Hermitian
randomly-weighted adjacency matrices of $\cal H$. Moreover, we report the asymptotic universal scaling of the average spectral properties of $\cal H$ with $\xi$, as $d$ increases.
\end{abstract}

\maketitle

\section{Introduction}

Identifying universal behaviors is arguably one of the central goals of science. We are often interested in uncovering the fundamental features and mechanisms underlying the behavior of the systems under study. In complex systems, identifying such patterns is particularly challenging, as we are often concerned with large systems characterized by non-trivial interaction patterns. In this context, random matrix theory (RMT) has proven to be a powerful tool~\cite{Oxford}. When applied to adjacency matrices, RMT provides a statistical framework for characterizing the structural properties of complex systems. Moreover, spectral properties can also have important implications for the dynamics of these systems. In particular, mean-field approaches to dynamical processes on graphs and hypergraphs often establish a connection between the spectral properties of adjacency matrices and dynamical quantities such as the critical point. In graphs, for instance, the quenched mean-field approximation predicts that the inverse of the leading eigenvalue determines the epidemic threshold~\cite{Mieghem2009,Pastor-Satorras2015,Arruda2018}. Interestingly, the localization properties of the corresponding leading eigenvector also provide information about the nature of the transition, which can be collective, sub-extensively localized, or localized on a finite number of nodes~\cite{Arruda2017,FerrazdeArruda_2020}. Although less extensively explored, similar relationships have also been reported for dynamical processes on hypergraphs~\cite{Higham2022,Higham2021,FerrazdeArruda2024}. These examples illustrate the relevance of spectral information for understanding complex systems, motivating a closer investigation of the statistical and localization properties of their spectra.

Hypergraphs are often referred to as higher-order networks because they encode many-body interactions~\cite{Battiston2021,Boccaletti2023}, which can be represented using tensors~\cite{qi_tensor_2017,Battiston2021,Boccaletti2023} or incidence matrices~\cite{Battiston2021,Boccaletti2023}. However, when studying dynamical processes such as random walks~\cite{Carletti2020,traversa2023}, diffusion~\cite{Arruda2021}, or contagion~\cite{Higham2022,Higham2021,FerrazdeArruda2024}, the relevant quantities are often associated with adjacency matrices constructed from products or weighted products of incidence matrices. Motivated by these connections, and inspired by RMT, we consider a randomly weighted model of the adjacency matrix $\mathbf{A}$ in which the weights are statistically independent Gaussian random variables. An advantage of this approach is that it allows us to connect and interpolate between known results. For instance, when restricted to 2-uniform hypergraphs, we recover results from graph theory~\cite{AMRS20,MAMRP15,AMGM18,PM26}. More importantly, our framework connects two well-known spectral ensembles, the Poisson Ensemble (PE) in the limit of an empty hypergraph and the Gaussian Orthogonal Ensemble (GOE) in the limit of a complete uniform hypergraph~\cite{M04}. This observation suggests a spectral transition from Poisson to GOE statistics as the number of hyperedges increases.

Here, we present a detailed numerical study of uniform random hypergraphs, focusing on the average number of nonisolated vertices and the asymptotic behavior of their average spectral properties. First, we build upon RMT results for Erd\"os-R\'enyi random graphs and random geometric graphs. For these graph models, the average number of nonisolated vertices, $\left\langle V_x \right\rangle$, follows $\langle V_x \rangle/|{\cal V}| \approx 1-\exp(-\gamma \left\langle k \right\rangle)$, where $\gamma$ is a constant of order one. Building on these results, we show that, for $d$-uniform hypergraphs in the regime $d/|{\cal V}|\ll 1$, the average number of nonisolated vertices behaves as $\langle V_x ({\cal H}) \rangle/|{\cal V}| \approx 1-\exp(-\xi)$, where we identify the universal scaling parameter $\xi= d|{\cal E}|/|{\cal V}|$, which is the average number of hyperedge incidences per vertex. Remarkably, the normalized average Shannon entropy of the eigenvectors of $\mathbf{A}$, follows the same scaling behavior for sufficiently large $d$. 
Interestingly, the eigenvalue statistics of $\mathbf{A}$, characterized by the average value of the eigenvalue spacing ratio and the average value of the ratio between nearest- and next-to-nearest neighbor eigenvalues, also approach an universal behavior as $d$ increases, suggesting the possibility of an asymptotic scaling in terms of $\xi$ for sufficiently large $d$.

The paper is organized as follows. In Sec.~\ref{sec:average}, we motivate and discuss our results on the average number of nonisolated vertices. In Sec.~\ref{sec:spectral}, we investigate the spectral statistics of $d$-uniform hypergraphs, focusing on eigenvalue properties in Sec.~\ref{sec:eigenvalues} and eigenvector properties in Sec.~\ref{sec:eigenvectors}. Finally, in Sec.~\ref{sec:conclusions}, we summarize and discuss our findings.

\subsection{Model of uniform random hypergraphs}

Here, we consider $d$--uniform (undirected) random hypergraphs $\cal H=(V,E)$ which consist of a set
of vertices $\cal V$ and a collection of hyperedges $\cal E$. In the $d$--uniform hypergraph, each hyperedge
contains precisely $d$ vertices. Therefore, a simple graph is a special case of a hypergraph, the 2--uniform
hypergraph, where each hyperedge only connects two vertices.
In our setup, the randomness of $\cal H$ comes from the fact that each hyperedge in set $\cal E$ connects
$d$ vertices chosen independently and uniformly at random from $\cal V$, with repeated hyperedges allowed. As usual, we denote the number of vertices
of $\cal H$ as $\cal |V|$ and the number of hyperedges of $\cal H$ as $\cal |E|$.

Below, we explore (statistically) structural and spectral properties of $\cal H$ as a function of the parameter
set $(d,\cal |V|,\cal |E|)$. More precisely, by fixing the pair $(d,\cal |V|)$ and increasing $\cal |E|$ from unity to
a given large value, we span the full transition from almost isolated nodes to almost complete hypergraphs.

\section{Average number of nonisolated vertices}
\label{sec:average}

Among a vast number of structural measures commonly used to characterize graphs and hypergraphs, here we choose to compute the average number of non isolated vertices of $\cal H$, $\left\langle V_x({\cal H}) \right\rangle$.
Indeed, we have already used $\left\langle V_x \right\rangle$ to characterize the structural properties of simple Erd\"os-R\'enyi random graphs (ERRGs) and simple random geometric graphs (RGGs); see e.g. Refs.~\cite{AMRS20,PM23,PMS25,MAM26}.

\begin{figure}[t]
\centering
\includegraphics[width=0.95\columnwidth]{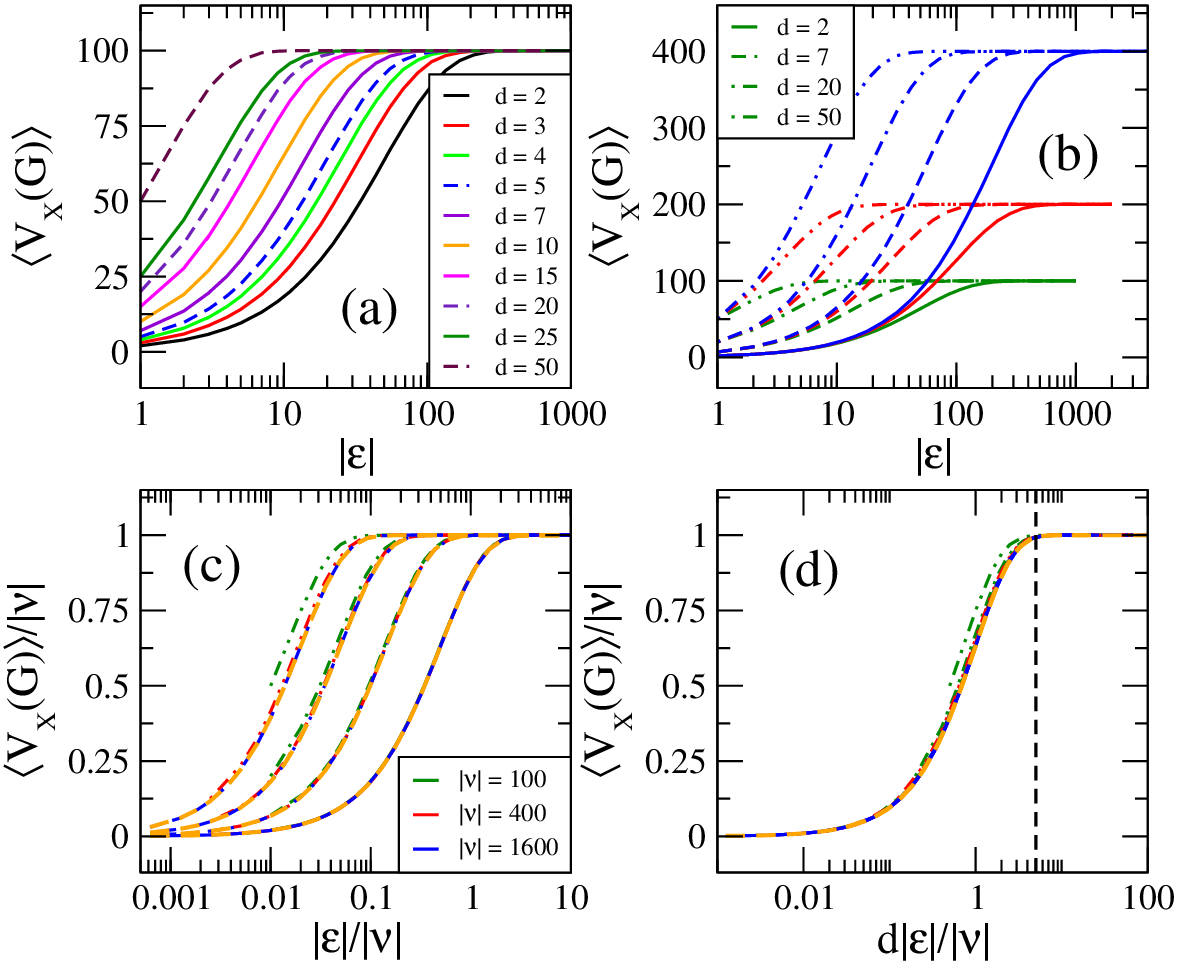}
\caption{(a,b) Average number of nonisolated vertices
$\left\langle V_x({\cal H}) \right\rangle$ as a function of the number of hyperedges $\cal |E|$
of $d$–uniform (undirected) random hypergraphs $\cal H=(V,E)$ of size $\cal |V|$.
In (a) hypergraphs of size ${\cal |V|}=100$ are considered, while in (b) the green, red and blue curves
correspond to hypergraphs of sizes ${\cal |V|}=100$, 200 and 400, respectively.
(c,d) $\left\langle V_x({\cal H}) \right\rangle/\cal |V|$
as a function of (c) ${\cal |E|}/\cal |V|$ and (d) $d{\cal |E|}/\cal |V|$.
Orange dashed lines in (c) are fittings of $1-\exp[-\gamma_d{\cal |E|}/{\cal |V|}]$ to the curves with ${\cal |V|}=1600$; from these fittings we found $\gamma_d\approx d$. The orange dashed line in (d) is Eq.~(\ref{Vxvsdk}). The vertical dashed line in (d) indicates $d{\cal |E|}/{\cal |V|}=5$.
All averages are computed over $10^6/\cal |V|$ random hypergraphs.}
\label{Fig01}
\end{figure}

In order to start our analysis, in Fig.~\ref{Fig01}(a) we present $\left\langle V_x({\cal H}) \right\rangle$ as a function of the number of hyperedges $\cal |E|$ of $d$–uniform random hypergraphs $\cal H$ of size ${\cal |V|}=100$. From this figure, we can clearly see that $\left\langle V_x({\cal H}) \right\rangle$ transits smoothly from a minimum to a maximum value as a function of $\cal |E|$. As expected, the minimum value of $\left\langle V_x({\cal H}) \right\rangle$, occurring at ${\cal |E|}=1$, coincides with $d$. That is, when there is one single hyperedge in the hypergraph the number of nonisolated vertices is just $d$. As examples, observe in Fig.~\ref{Fig01}(a) that $\left\langle V_x({\cal H}) \right\rangle_{{\cal |E|}=1}=2$, 25, and 50 for $d=2$, 25, and 50, respectively.
Evidently, the upper limiting value of $\left\langle V_x({\cal H}) \right\rangle$ is ${\cal |V|}=100$ for any $d$. Then, in Fig.~\ref{Fig01}(b) we present again $\left\langle V_x({\cal H}) \right\rangle$ vs.~$\cal |E|$ but now for three different hypergraph sizes: ${\cal |V|}=100$, 200, and 400. For each hypergraph size we report four values of $d$ (2, 7, 20, and 50). With this figure, we verify that the curves
$\left\langle V_x({\cal H}) \right\rangle$ vs.~$\cal |E|$ approach $\cal |V|$ as $\cal |E|$ increases.

From Figs.~\ref{Fig01}(a) and~\ref{Fig01}(b) we can observe that the curves $\left\langle V_x({\cal H}) \right\rangle$ vs.~$\cal |E|$ have the same shape for different values of $d$ and $\cal |V|$ but are displaced to the left on the $\cal |E|-$axis when increasing $d$ and reach a larger maximum for
increasing $\cal |V|$. This indicates the possible scaling of the curves $\left\langle V_x({\cal H}) \right\rangle$ vs.~$\cal |E|$.

It is indeed relevant to recall that for ERRGs and RGGs, which are 2–uniform random hypergraphs, the ratio $\left\langle V_x \right\rangle/\cal |V|$ has been shown to depend only on the average degree $\left\langle k \right\rangle$ as~\cite{AMRS20, PM23, PMS25, MAM26}
\begin{equation}
\langle V_x \rangle/{\cal |V|} \approx 1-\exp(-\gamma \left\langle k \right\rangle) ,
\label{Vxvsk}
\end{equation}
where $\gamma$ is a constant of the order of one.

For a simple graph ($d=2$), the average degree is
\begin{equation}
\left\langle k \right\rangle =\frac{2{\cal |E|}}{{\cal |V|}}.
\label{kmean}
\end{equation}
Thus, Eq.~(\ref{Vxvsk}) can also be expressed in terms of the ratio ${\cal |E|}/{\cal |V|}$. Motivated by this observation, in Fig.~\ref{Fig01}(c) we plot
$\left\langle V_x({\cal H}) \right\rangle/{\cal |V|}$ as a function of
${\cal |E|}/{\cal |V|}$.

In Fig.~\ref{Fig01}(c) we have used ${\cal |V|}=100$, 400, and 1600 and $d=2$, 7, 20, and 50.
Remarkably, not only for $d=2$, but once $d$ is fixed, the curves $\left\langle V_x({\cal H}) \right\rangle/\cal |V|$
vs.~${\cal |E|}/\cal |V|$ fall one on top of the other for different $\cal |V|$; note that each group of curves in Fig.~\ref{Fig01}(c)
corresponds to a different value of $d$ (2, 7, 20, and 50, from right to left).

Moreover, we have performed fittings of the function
\begin{equation}
\frac{\left\langle V_x({\cal H})\right\rangle}{{\cal |V|}} =
1-\exp\left(
-\gamma_d\frac{{\cal |E|}}{{\cal |V|}}
\right)
\label{Vxfit}
\end{equation}
to the curves with ${\cal |V|}=1600$, with $\gamma_d$ as a fitting constant, and found
$\gamma_d\approx d$; see the orange dashed lines in Fig.~\ref{Fig01}(c).

We observe that Eq.~(\ref{Vxfit}), with $\gamma_d\approx d$, reproduces our numerical data very well; therefore, in the following we attempt to provide an analytical basis for it.

For a fixed vertex $v$, the probability that it belongs to a randomly chosen $d$–uniform hyperedge is
\begin{equation}
P(v\in e) = \frac{\binom{{\cal |V|}-1}{d-1}}
{\binom{{\cal |V|}}{d}} =\frac{d}{{\cal |V|}}.
\label{Pve}
\end{equation}
Therefore, the probability that $v$ does not belong to a given hyperedge is
$1-d/{\cal |V|}$. Since in our model the hyperedges are selected independently and repeated
hyperedges are allowed, the probability that $v$ remains isolated after ${\cal |E|}$ hyperedges
have been generated is
\begin{equation}
P_{\mathrm{iso}}=\left(1-\frac{d}{{\cal |V|}} \right)^{{\cal |E|}}.
\label{Piso}
\end{equation}
Thus, the probability that $v$ belongs to at least one hyperedge is
\begin{equation}
P_{\mathrm{noniso}}=1-\left(1-\frac{d}{{\cal |V|}} \right)^{{\cal |E|}}.
\end{equation}
By summing this probability over all vertices, the average number of nonisolated vertices is
\begin{equation}
\left\langle V_x({\cal H}) \right\rangle={\cal |V|}\left[1-\left(1-\frac{d}{{\cal |V|}}\right)^{{\cal |E|}}\right].
\label{Vxexact}
\end{equation}

For $d/{\cal |V|}\ll1$, we can write
\begin{equation}
\left(1-\frac{d}{{\cal |V|}}\right)^{{\cal |E|}}=
\exp\left[{\cal |E|}\ln\left(1-\frac{d}{{\cal |V|}}\right)\right].
\end{equation}
Using
\begin{equation}
\ln(1-x)=-x+{\cal O}(x^2),\qquad x\ll1,
\end{equation}
we obtain, to leading order,
\begin{equation}
\left(1-\frac{d}{{\cal |V|}}\right)^{{\cal |E|}}\approx\exp\left(-d\frac{{\cal |E|}}{{\cal |V|}}\right).
\label{PisoApprox}
\end{equation}
Therefore, Eq.~(\ref{Vxexact}) becomes
\begin{equation}
\langle V_x({\cal H}) \rangle \approx {\cal |V|}\left[ 1-\exp \left( -d\frac{{\cal |E|}}{\cal |V|} \right) \right] .
\label{Vxvsdk}
\end{equation}

Thus, Eq.~(\ref{Vxvsdk}) follows analytically from Eq.~(\ref{Vxexact}) in the limit
$d\ll{\cal |V|}$. Moreover, comparing Eq.~(\ref{Vxvsdk}) with Eq.~(\ref{Vxfit}) shows that the
numerical result $\gamma_d\approx d$ is the expected behavior in this regime.

In the same regime, $d\ll{\cal |V|}$, Eq.~(\ref{Vxvsdk}) implies that the ratio
$\left\langle V_x({\cal H}) \right\rangle/\cal |V|$ depends on the scaling parameter
\begin{equation}
\xi \equiv d\frac{{\cal |E|}}{\cal |V|} .
\label{xi}
\end{equation}

Notice that $\xi$ also corresponds to the average degree. Indeed, since $k_i^{(\mathrm{h})}$ denotes the number of hyperedges incident on vertex $i$, then each hyperedge contributes with $d$ incidences and therefore
\begin{equation}
\sum_{i=1}^{{\cal |V|}}k_i^{(\mathrm{h})}=d{\cal |E|},
\end{equation}
so that
\begin{equation}
\left\langle k^{(\mathrm{h})}\right\rangle= d\frac{{\cal |E|}}{{\cal |V|}}=\xi.
\label{khmean}
\end{equation}

That is, in the regime of $d\ll{\cal |V|}$, when the parameter $\xi$ is fixed, the ratio $\left\langle V_x({\cal H}) \right\rangle/\cal |V|$ is also fixed. This is indeed verified in Fig.~\ref{Fig01}(d) where we observe an excellent collapse of almost all curves $\left\langle V_x({\cal H}) \right\rangle/\cal |V|$ when plotted as a function of $\xi$; except for the curve with $d=50$ and ${\cal |V|}=100$, see the green dot-dashed line in Fig.~\ref{Fig01}(d).

The deviation of the the curve with $d=50$ and ${\cal |V|}=100$ in Fig.~\ref{Fig01}(d) from the {\it universal} behaviour dicated by Eq.~(\ref{Vxvsdk}) is consistent with the approximation used above: In this case, $d/{\cal |V|}=1/2$, and therefore the condition $d/{\cal |V|}\ll1$ is not fulfilled; so higher-order terms in the expansion of $\ln(1-d/{\cal |V|})$ can no longer be neglected. Equation~(\ref{Vxexact}), however, remains exact for the random-hypergraph model considered here.

\section{Spectral statistics}
\label{sec:spectral}

The hypergraph $\cal H=(V,E)$ is usually represented by the incidence matrix $\mathbf{H}\in (0,1)^{{\cal |V|}\times{\cal |E|}}$, where each entry $\mathbf{H}(v,e)$ indicates whether the
vertex $v$ is in the hyperedge $e$:
\begin{equation}
\mathbf{H}(v,e) = \left\{
\begin{array}{cl}
1 & \mbox{if} \ v \in e, \\
0 & \mbox{if} \ v \notin e.
\end{array}
\right.
\label{H}
\end{equation}

We characterize the spectral properties of $\cal H$ by the use of the randomly-weighted {\it adjacency} matrix:
\begin{equation}
[\mathbf{A}]_{ij}=\left\{
\begin{array}{cl}
\sqrt{2}\mu_{ii} & \mbox{if} \ i = j, \\
\mu_{ij} & \mbox{if} \ [\mathbf{HH}^{\tbox{T}}]_{ij} > 0, \\
0 & \mbox{if} \ [\mathbf{HH}^{\tbox{T}}]_{ij} = 0.
\end{array}
\right.
\label{A}
\end{equation}
Here, we choose $\mu_{ij}$ as statistically independent random variables drawn from a normal distribution with
zero mean and variance one. We set $\mu_{ij}=\mu_{ji}$, so $\mathbf{A}$ is a real symmetric matrix representing undirected random hypergraphs. With this definition for $\mathbf{A}$, in the case of 2--uniform hypergraphs, we
recover the randomly-weighted adjacency matrix used in several previous studies, see  e.g.~Refs.~\cite{AMRS20,MAMRP15,AMGM18,PM26}.
Moreover, according to Eq.~(\ref{A}), diagonal random matrices are obtained when all vertices are isolated (i.e.~${\cal |E|}=0$),
whereas full real and symmetric random matrices are recovered for complete hypergraphs. These two limit
cases are known, in random-matrix-theory (RMT) terms, as the Poisson Ensemble (PE) and the Gaussian Orthogonal
Ensemble (GOE), respectively~\cite{M04}. Therefore, for any fixed pair $(d,\cal |V|)$ when $d\ll \cal |V|$, we expect
to observe a transition from the PE to the GOE by increasing $\cal |E|$ from zero to a given large value.

\subsection{Random matrix theory measures}

In this work we characterize the eigenvalue and eigenvector properties of the randomly-weighted
matrices of Eq.~(\ref{A}) by the use of well-known RMT measures.

On the one hand we characterize the real spectra of the Hermitian matrix $\mathbf{A}$ by computing the
average value of the eigenvalue spacing ratio $r_\mathbb{R}$. Given the real ordered spectrum
$\lambda_1<\lambda_2<\cdots<\lambda_{{\cal |V|}-1}<\lambda_{\cal |V|}$, the $i$-th ratio $r_\mathbb{R}^i$
reads as~\cite{OH07,ABGR13}
\begin{equation}
\label{rR}
r_\mathbb{R}^i = \frac{\min(\lambda_{i+1}- \lambda_i,\lambda_{i}- \lambda_{i-1})}{\max(\lambda_{i+1}- \lambda_i,\lambda_{i}- \lambda_{i-1})} \ .
\end{equation}
Here, $r_\mathbb{R}\in[0,1]$.
Additionally we also compute the average value of the ratio between nearest- and next-to-nearest neighbor
eigenvalues $r_\mathbb{C}$, which was originally proposed to characterize complex spectra but it can also
be computed for real spectra. $r_\mathbb{C}$ is defined as follows.
Given the complex spectrum $\{ \lambda_i \}$ the $i$-th ratio $r_\mathbb{C}^i$
reads as~\cite{SRP20}
\begin{equation}
r_\mathbb{C}^i = \frac{\left| \lambda^{NN}_i - \lambda_i \right|}{\left| \lambda^{NNN}_i - \lambda_i \right|} \ ,
\label{rC}
\end{equation}
where $\lambda^{NN}_i$ and $\lambda^{NNN}_i$ are, respectively, the nearest and the next-to-nearest
neighbors of $\lambda_i$. Note that, as well as $r_\mathbb{R}$, $r_\mathbb{C}\in[0,1]$.
In the case of random graphs and networks, $\left\langle r_\mathbb{R} \right\rangle$ and
$\left\langle r_\mathbb{C} \right\rangle$ have been used as complexity indicators able to characterize the
transition between isolated vertices and complete graphs; see e.g.~\cite{AMRS20,PRRCM20,PM23}.

On the other hand we characterize the eigenvectors of $\mathbf{A}$ by computing their
Shannon entropies $S$. For the $i$-th normalized eigenvector $\Psi^i$, i.e. $\sum_{j=1}^{\cal |V|} | \Psi^i_j |^2 =1$,
we have~\cite{S48}
\begin{equation}
\label{S}
S_i = -\sum_{j=1}^{\cal |V|} \left| \Psi^i_j \right|^2 \ln \left| \Psi^i_j \right| ^2 .
\end{equation}
In general, $\left\langle S \right\rangle$ measures the extension of eigenvectors on a given basis and, in the case of
random graphs and networks, it has been used to prove percolation transitions; see e.g.~\cite{MAMRP15,PRRCM20,PM23}.

In what follows we use exact numerical diagonalization to obtain the eigenvalues $\lambda_i$ and
eigenvectors $\Psi^i$ ($i =1,\ldots,\cal |V|$) of ensembles of Hermitian adjacency matrices $\mathbf{A}$
characterized by the parameter set $(d,\cal |V|,\cal |E|)$.

\subsection{Eigenvalue properties}
\label{sec:eigenvalues}

\begin{figure}[!t]
\includegraphics[width=0.95\columnwidth]{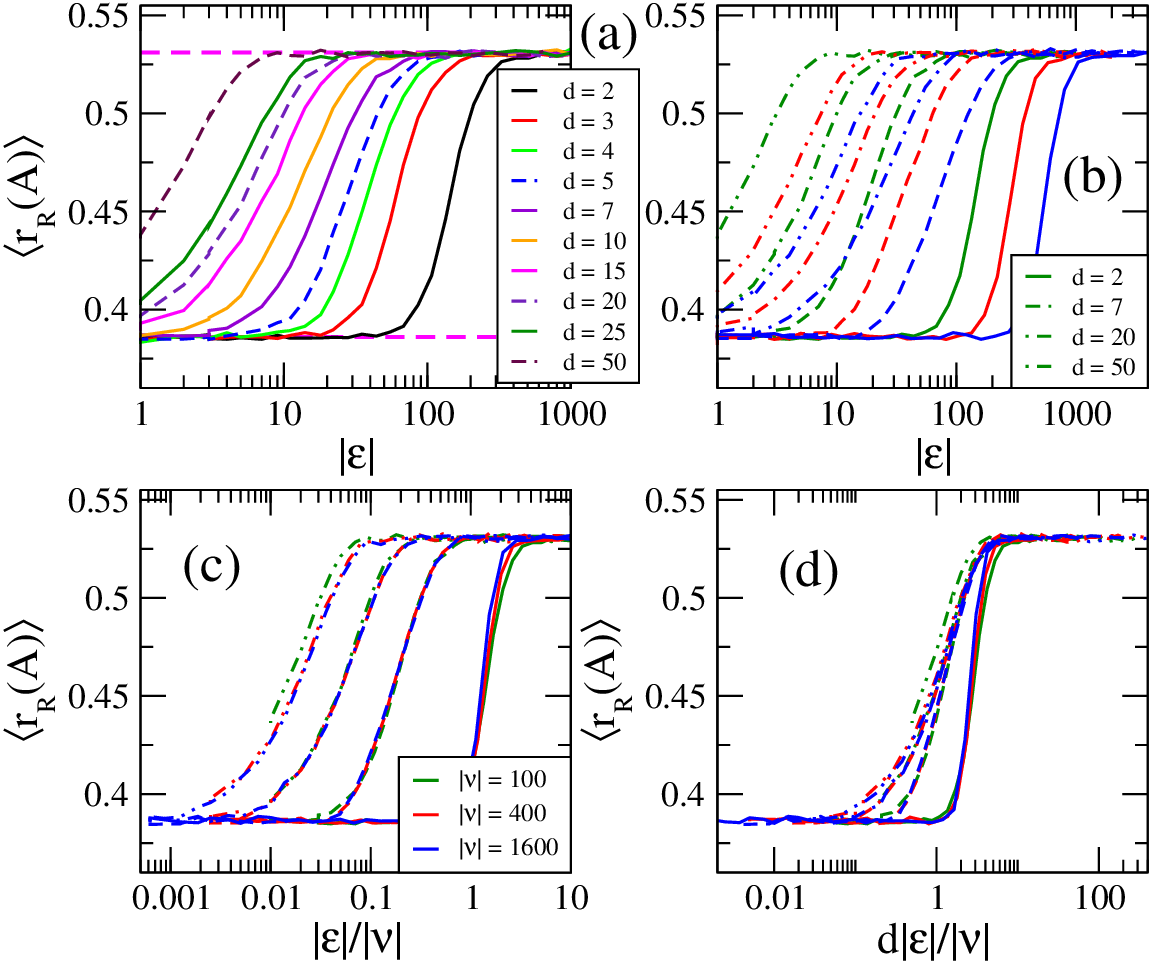}
\caption{(a,b) Average ratio $\left\langle r_\mathbb{R}(\mathbf{A}) \right\rangle$
as a function of the number of hyperedges $\cal |E|$
of $d$--uniform (undirected) random hypergraphs $\cal H=(V,E)$ of size $\cal |V|$.
In (a) hypergraphs of size ${\cal |V|}=100$ are considered, while in (b) the green, red and blue curves
corresponds to hypergraphs of sizes ${\cal |V|}=100$, 200 and 400, respectively.
Horizontal dashed lines in (a) correspond to the PE and GOE predictions for
$\left\langle r_\mathbb{R}(\mathbf{A}) \right\rangle$:
$\langle r_{\mathbb{R}}\rangle_{\tbox{PE}}\approx 0.386$~\cite{ABGR13} and
$\langle r_{\mathbb{R}}\rangle_{\tbox{GOE}}\approx 0.531$~\cite{ABGR13}.
(c,d) $\left\langle  r_\mathbb{R}(\mathbf{A}) \right\rangle$
as a function of (c) ${\cal |E|}/\cal |V|$ and (d) $d{\cal |E|}/\cal |V|$.
In (c,d) data for $d=2$, 7, 20 and 50 (from right to left) is presented.
All averages are computed over $10^6$ ratios.}
\label{Fig02}
\end{figure}

\begin{figure}[t]
\centering
\includegraphics[width=0.95\columnwidth]{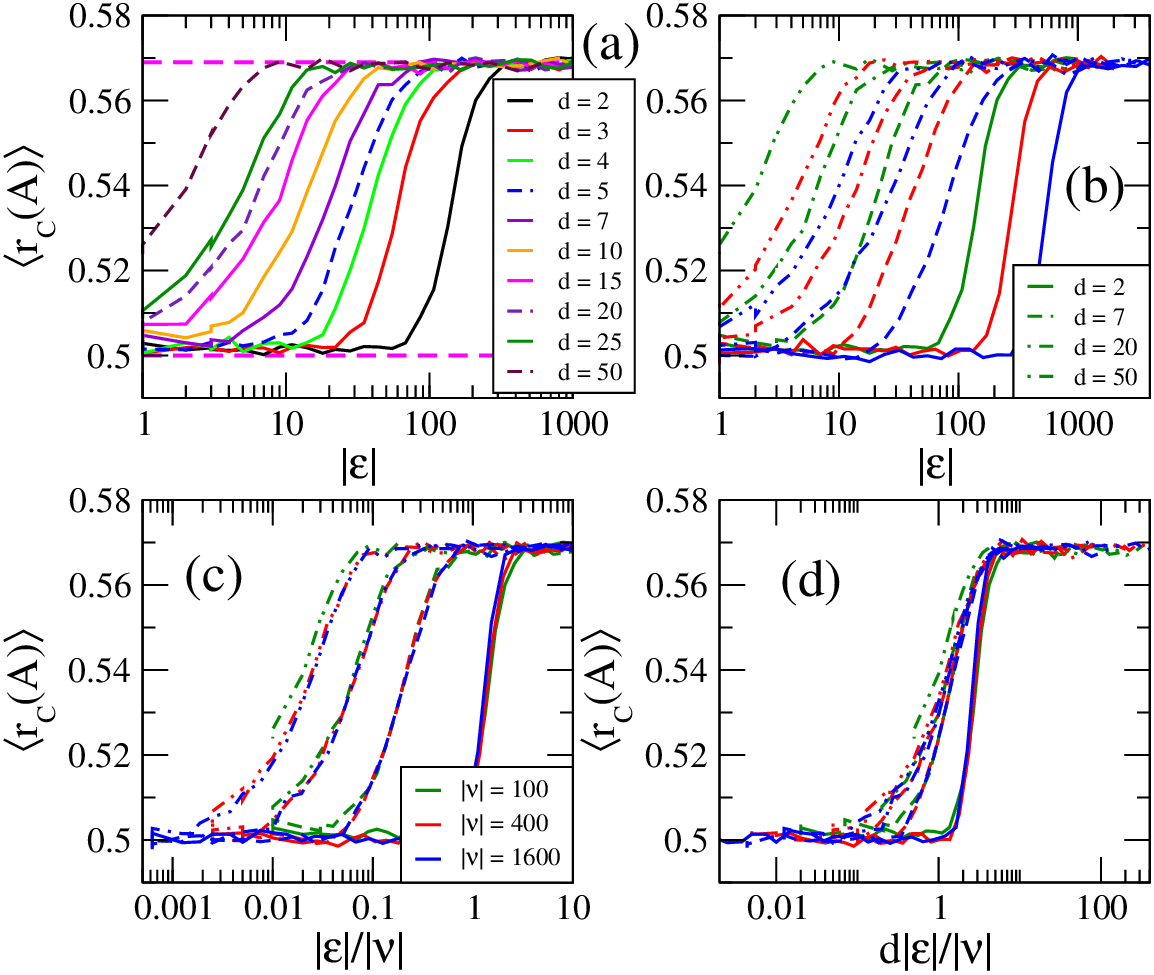}
\caption{(a,b) Average ratio $\left\langle r_\mathbb{C}(\mathbf{A}) \right\rangle$
as a function of the number of hyperedges $\cal |E|$
of $d$--uniform (undirected) random hypergraphs $\cal H=(V,E)$ of size $\cal |V|$.
In (a) hypergraphs of size ${\cal |V|}=100$ are considered, while in (b) the green, red and blue curves
correspond to hypergraphs of sizes ${\cal |V|}=100$, 200 and 400, respectively.
Horizontal dashed lines in (a) correspond to the PE and GOE predictions for
$\left\langle r_\mathbb{C}(\mathbf{A}) \right\rangle$:
$\langle r_{\mathbb{C}}\rangle_{\tbox{PE}}\approx 0.5$~\cite{SRP20} and
$\langle r_{\mathbb{C}}\rangle_{\tbox{GOE}}\approx 0.569$~\cite{PRRCM20}.
(c,d) $\left\langle  r_\mathbb{C}(\mathbf{A}) \right\rangle$
as a function of (c) ${\cal |E|}/\cal |V|$ and (d) $d{\cal |E|}/\cal |V|$.
In (c,d) data for $d=2$, 7, 20 and 50 (from right to left) is presented.
All averages are computed over $10^6$ ratios.}
\label{Fig03}
\end{figure}

In Figs.~\ref{Fig02}(a) and~\ref{Fig03}(a) we present the average value
of the eigenvalue spacing ratio $\left\langle r_\mathbb{R}(\mathbf{A}) \right\rangle$ and the
average value of the ratio between nearest- and next-to-nearest neighbor eigenvalues
$\left\langle r_\mathbb{C}(\mathbf{A}) \right\rangle$ as a function of the number of hyperedges $\cal |E|$
of $d$--uniform (undirected) random hypergraphs $\cal H$ of size ${\cal |V|}=100$.


From Figs.~\ref{Fig02}(a) and~\ref{Fig03}(a) we can see that, for $d\le 10$,
both ratios, $\left\langle r_\mathbb{R}(\mathbf{A}) \right\rangle$ and
$\left\langle r_\mathbb{C}(\mathbf{A}) \right\rangle$, transit from a minimum
to a maximum value as a function of $\cal |E|$.
As expected, the minimum and maximum values of both ratios coincide with the
corresponding predictions for the PE and the GOE;
see the dashed horizontal lines in Figs.~\ref{Fig02}(a) and~\ref{Fig03}(a).
Note that for $d>10$ both ratios $\left\langle r_\mathbb{R}(\mathbf{A}) \right\rangle$ and
$\left\langle r_\mathbb{C}(\mathbf{A}) \right\rangle$ are larger than the corresponding PE
values even for ${\cal |E|}=1$. This is because the PE prediction is expected to hold for
almost diagonal random matrices and in our random matrix model this condition requires
$d\ll \cal |V|$. In fact, by increasing $\cal |V|$, see Figs.~\ref{Fig02}(b) and~\ref{Fig03}(b),
the curves $\left\langle r_\mathbb{R}(\mathbf{A}) \right\rangle$ vs.~$\cal |E|$ and $\left\langle r_\mathbb{C}(\mathbf{A}) \right\rangle$ vs.~$\cal |E|$ are displaced to the right on the ${\cal |E|}-$axis. Therefore, we observe the full PE-to-GOE transition on
both ratios for $d=20$ when ${\cal |V|}=200$ and for $d=50$ when ${\cal |V|}=400$.

Now, following the scaling analysis of $\left\langle V_x({\cal H}) \right\rangle$ of the
previous Section, in Figs.~\ref{Fig02}(c) and~\ref{Fig03}(c) we plot
$\left\langle r_\mathbb{R}(\mathbf{A}) \right\rangle$ and
$\left\langle r_\mathbb{C}(\mathbf{A}) \right\rangle$ as a function of ${\cal |E|}/\cal |V|$.
There, we clearly observe that once $d$ is fixed, the curves
$\left\langle r_\mathbb{R}(\mathbf{A}) \right\rangle$ vs.~${\cal |E|}/\cal |V|$ and
$\left\langle r_\mathbb{C}(\mathbf{A}) \right\rangle$ vs.~${\cal |E|}/\cal |V|$ fall one on top of the
other for different $\cal |V|$; note that each group of curves in Figs.~\ref{Fig02}(c) and~\ref{Fig03}(c)
correspond to a different value of $d$ (2, 7, 20, and 50, from right to left).

Finally, in Figs.~\ref{Fig02}(d) and~\ref{Fig03}(d) we plot
$\left\langle r_\mathbb{R}(\mathbf{A}) \right\rangle$ and
$\left\langle r_\mathbb{C}(\mathbf{A}) \right\rangle$ as a function of $d{\cal |E|}/\cal |V|$, the
parameter that scales $\left\langle V_x({\cal H}) \right\rangle/\cal |V|$ in the regime $d/{\cal |V|}\ll 1$; see Eq.~(\ref{Vxvsdk}).
Here, in contrast with $\left\langle V_x({\cal H}) \right\rangle/\cal |V|$, we do not observe the scaling of the ratios $\left\langle r_\mathbb{R}(\mathbf{A}) \right\rangle$ and $\left\langle r_\mathbb{C}(\mathbf{A}) \right\rangle$ with $d{\cal |E|}/\cal |V|$. However, the curves for $\left\langle r_\mathbb{R}(\mathbf{A}) \right\rangle$ and $\left\langle r_\mathbb{C}(\mathbf{A}) \right\rangle$ progressively approach a {\it universal} behavior as $d$ increases, suggesting an asymptotic scaling in terms of $\xi$ for sufficiently large $d$.

\subsection{Eigenvector properties}
\label{sec:eigenvectors}

\begin{figure}[t]
\centering
\includegraphics[width=0.95\columnwidth]{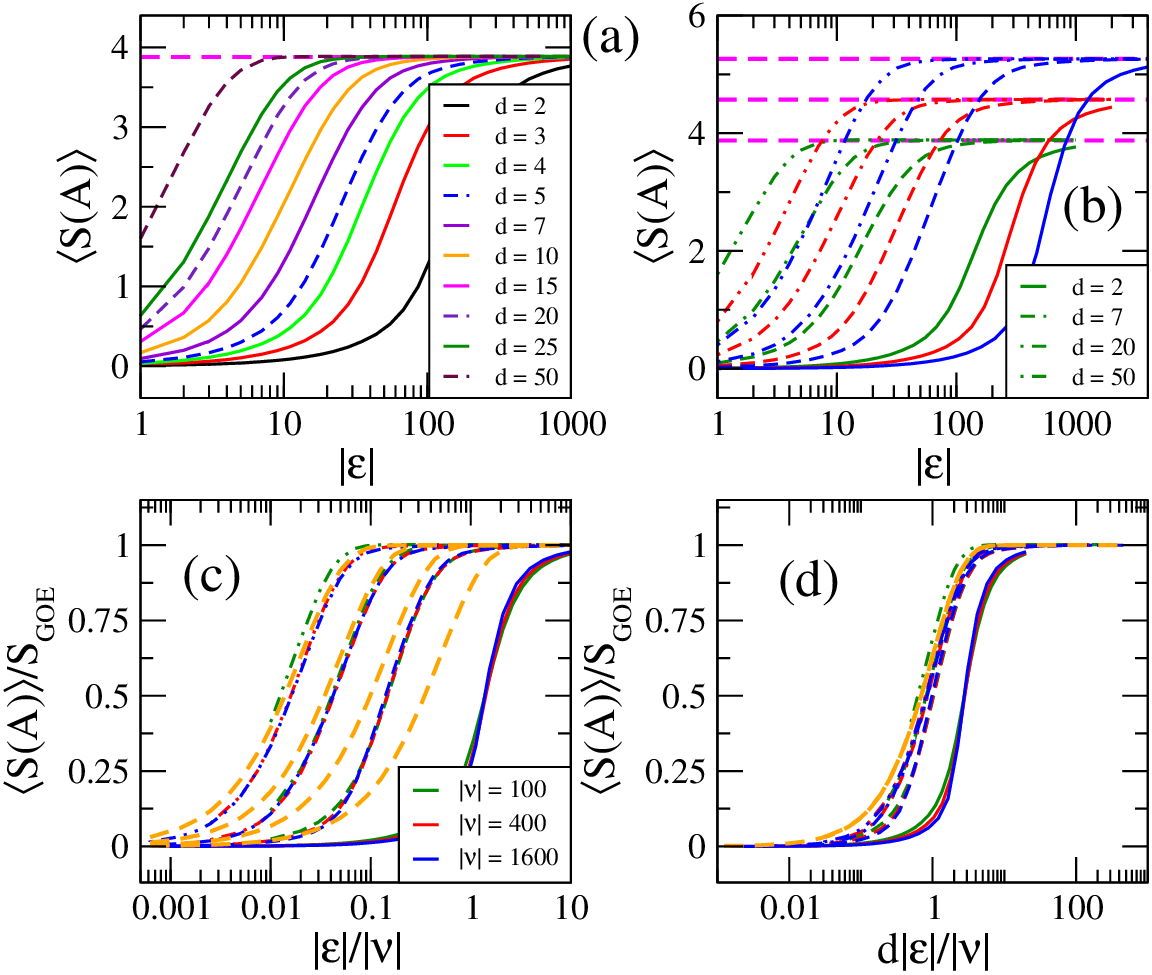}
\caption{(a,b) Average Shannon entropy $\left\langle S(\mathbf{A}) \right\rangle$
as a function of the number of hyperedges $\cal |E|$
of $d$--uniform (undirected) random hypergraphs $\cal H=(V,E)$ of size $\cal |V|$.
In (a) hypergraphs of size ${\cal |V|}=100$ are considered, while in (b) the green, red and blue curves
correspond to hypergraphs of sizes ${\cal |V|}=100$, 200 and 400, respectively.
Horizontal dashed lines in (a,b) correspond to the GOE predictions for
$\left\langle S(\mathbf{A}) \right\rangle$:
$S_{\tbox{GOE}}\approx \ln({\cal |V|}/2.07)$.
(c,d) $\left\langle S(\mathbf{A}) \right\rangle/S_{\tbox{GOE}}$
as a function of (c) ${\cal |E|}/\cal |V|$ and (d) $d{\cal |E|}/\cal |V|$.
In (c,d) data for $d=2$, 7, 20 and 50 (from right to left) is presented.
Orange dashed lines in (c) are Eq.~(\ref{Vxvsdk}).
Orange dashed line in (d) is Eq.~(\ref{X}).
All averages are computed over $10^6$ entropies.}
\label{Fig04}
\end{figure}

Now we turn to the eigenvector properties. Then, in Fig.~\ref{Fig04} we present the average
Shannon entropy $\left\langle S(\mathbf{A}) \right\rangle$
of $d$--uniform (undirected) random hypergraphs $\cal H$.

Indeed, from Fig.~\ref{Fig04} we can make similar observations as those made from
Figs.~\ref{Fig02}-\ref{Fig03} in the previous Subsection for the ratios
$\left\langle r_\mathbb{R}(\mathbf{A}) \right\rangle$ and
$\left\langle r_\mathbb{C}(\mathbf{A}) \right\rangle$.
Namely:
\begin{itemize}
\item[(i)]
For small enough $d$, $\left\langle S(\mathbf{A}) \right\rangle$ transits from a minimum
to a maximum value as a function of $\cal |E|$; see Figs.~\ref{Fig04}(a,b).

\item[(ii)]
The minimum value of $\left\langle S(\mathbf{A}) \right\rangle$, as expected, correspond
to that of diagonal matrices: $S_{\tbox{PE}}=0$; see Figs.~\ref{Fig04}(a,b).

\item[(iii)]
The maximum value of $\left\langle S(\mathbf{A}) \right\rangle$ coincides with the
corresponding predictions for the GOE: $S_{\tbox{GOE}}\approx \ln({\cal |V|}/2.07)$; see the
horizontal dashed lines in Figs.~\ref{Fig04}(a,b).

\item[(iv)]
To observe the full PE-to-GOE transition of $\left\langle S(\mathbf{A}) \right\rangle$ as
a function of $\cal |E|$, $d\ll \cal |V|$ is needed.

\item[(v)]
Once $d$ is fixed, the curves
$\left\langle S(\mathbf{A}) \right\rangle/S_{\tbox{GOE}}$ vs.~${\cal |E|}/\cal |V|$ fall one on top of the
other for different $\cal |V|$; note that each group of curves in Figs.~\ref{Fig04}(c)
correspond to a different value of $d$ (2, 7, 20, and 50, from right to left).

\item[(vi)]
The curves $\left\langle S(\mathbf{A}) \right\rangle/S_{\tbox{GOE}}$
vs.~$d{\cal |E|}/\cal |V|$ seem to approach a universal curve for sufficiently large $d$.

\end{itemize}

\section{Discussion and conclusions}
\label{sec:conclusions}

In this paper we have performed a numerical study of some structural and spectral properties of
$d$--uniform (undirected) random hypergraphs $\cal H=(V,E)$.
Specifically, as a structural measure we choose the average number of nonisolated vertices of $\cal H$,
$\langle V_x (\cal H) \rangle$, while we characterize the spectral properties of the randomly-weighted
adjacency matrix $\mathbf{A}$ by the use of standard RMT measures:
the average value of the eigenvalue spacing ratio $\left\langle r_\mathbb{R}(\mathbf{A}) \right\rangle$,
the average value of the ratio between nearest- and next-to-nearest neighbor eigenvalues
$\left\langle r_\mathbb{C}(\mathbf{A}) \right\rangle$, and the average
Shannon entropy $\left\langle S(\mathbf{A}) \right\rangle$ of the eigenvectors.

We identified the average degree $\xi= d|{\cal E}|/|{\cal V}|$ as the scaling parameter of $\langle V_x (\cal H) \rangle$ in the regime $d/|{\cal V}|\ll 1$. More precisely, for the random-hypergraph ensemble considered here, $\langle V_x (\cal H) \rangle$ is exactly given by Eq.~(\ref{Vxexact}), while in the regime $d/|{\cal V}| \ll 1$ it reduces to Eq.~(\ref{Vxvsdk}), i.e. $\langle V_x ({\cal H}) \rangle/|{\cal V}| \approx 1 - \exp(-\xi)$.
Moreover, Eq.~(\ref{Vxvsdk}) accurately reproduces the numerically obtained $\langle V_x (\cal H) \rangle$ in the regime $d/|{\cal V}|\ll 1$; see Fig.~\ref{Fig01}(d).
Equation~(\ref{Vxvsdk}) is particularly useful to predict
$\langle V_x (\cal H) \rangle$ for a given combination
of parameters $(d,{\cal |E|},\cal |V|)$ within this regime.
For example, to get a hypergraph in which almost all vertices are noninsolated,
i.e.~$\langle V_x ({\cal H}) \rangle/{\cal |V|}\approx 1$, we need at least $d{\cal |E|/|V|}\approx 5$; see the
vertical dashed line in Fig.~\ref{Fig01}(d). Also, if we need a hypergraph with half of the vertices non isolated,
i.e.~$\langle V_x ({\cal H}) \rangle/{\cal |V|}\approx 1/2$, the ratio $d{\cal |E|/|V|}$ should be approximately
set to $\ln (2)$.

In addition, our numerical results suggest that the average spectral properties develop an asymptotic universal scaling in terms of $\xi$ as $d$ increases; see Figs.~\ref{Fig02}(d), \ref{Fig03}(d), and~\ref{Fig04}(d).

We finally want to add that in Ref.~\cite{AMRS20} it was numerically shown that the
Shannon entropies of the eigenvectors of the randomly-weighted adjacency matrices of simple RGGs
are highly correlated with the number of non isolated graph vertices. Namely, both averaged and
normalized quantities are well described by the same equation:
\begin{equation}
X \approx 1-\exp \left( -\xi \right) .
\label{X}
\end{equation}
Here, $X$ represents both $\left\langle S \right\rangle/S_{\tbox{GOE}}$ and $\langle V_x \rangle/{\cal |V|}$.
Moreover, apparently, for hypergraphs with $d\gg 1$  the same applies:
Note that by increasing $d$ the curves $\left\langle S(\mathbf{A}) \right\rangle/S_{\tbox{GOE}}$ get
closer to Eq.~(\ref{Vxvsdk}); i.e.~compare the numerical data with the orange dashed lines in
Fig.~\ref{Fig04}(c). That is, while the data for $\left\langle S(\mathbf{A}) \right\rangle/S_{\tbox{GOE}}$
is quite far from Eq.~(\ref{Vxvsdk}) when $d=2$, both are very close when $d=50$.
In addition, in Fig.~\ref{Fig04}(d) we are including Eq.~(\ref{X}) as the orange dashed curve.
Therefore, we surmise that Eq.~(\ref{X}) also describes both
$\langle V_x({\cal H}) \rangle/{\cal |V|}$ and $\left\langle S(\mathbf{A}) \right\rangle/S_{\tbox{GOE}}$ for $d\gg 1$, provided that $d/|{\cal V}| \ll 1$.

In addition to the reported scalings, our results suggest several directions for future research, both from theoretical and applied perspectives. From a theoretical perspective, natural extensions include the investigation of non-uniform hypergraphs and their scaling properties. Another promising direction is to investigate the singular-value statistics of incidence matrices from an RMT perspective, potentially providing complementary insights into the structural properties of different classes of hypergraphs. From an applied perspective, a natural next step is to investigate the implications of our findings for dynamical processes. In particular, we would like to explore the dynamical implications of the eigenvector-delocalization transition reported here.

Furthermore, we would like to highlight that we are not aware of other studies that employ tools and techniques from RMT to explore universal properties of hypergraphs. Therefore, we hope that our results will serve to motivate further research—both numerical and analytical—along this line.

\section*{Acknowledgements}
J.A.M.-B. thanks support from SECIHTI (Grant No.~CBF-2025-I-2236), Mexico.
G.F.A. was supported by the Funda\c{c}\~ao de Amparo \`a Pesquisa do Estado de S\~ao Paulo (FAPESP), Process Nos.~2024/16711-8 and 2025/04409-8.



\begin{thebibliography}{00}

\bibitem{Oxford}
The Oxford Handbook of Random Matrix Theory, 
edited by G. Akemann, J. Baik, and P. Di Francesco 
(Oxford University Press, New York, 2011).

\bibitem{Pastor-Satorras2015}
R. Pastor-Satorras, C. Castellano, P. Van Mieghem, and A. Vespignani,
Epidemic processes in complex networks,
Rev. Mod. Phys. {\bf 87}, 925 (2015).

\bibitem{Arruda2018}
G. F. de Arruda, F. A. Rodrigues, and Y. Moreno,
Fundamentals of spreading processes in single and multilayer complex networks,
Phys. Rep. {\bf 756}, 1 (2018).

\bibitem{Mieghem2009}
P. Van Mieghem, J. Omic, and R. Kooij,
Virus spread in networks,
IEEE/ACM Trans. Netw. {\bf 17}, 1 (2009).

\bibitem{FerrazdeArruda_2020}
G. F. de Arruda, J. A. M\'endez-Berm\'udez, F. A. Rodrigues, and Y. Moreno,
Universality of eigenvector delocalization and the nature of the SIS phase transition in multiplex networks,
J. Stat. Mech. (2020) 103405.

\bibitem{Arruda2017}
G. F. de Arruda, E. Cozzo, T. P. Peixoto, F. A. Rodrigues, and Y. Moreno,
Disease localization in multilayer networks,
Phys. Rev. X {\bf 7}, 011014 (2017).

\bibitem{Higham2021}
D. J. Higham and H.-L. de Kergorlay,
Epidemics on hypergraphs: spectral thresholds for extinction,
Proc. R. Soc. A {\bf 477}, 20210232 (2021).

\bibitem{FerrazdeArruda2024}
G. Ferraz de Arruda, A. Aleta, and Y. Moreno,
Contagion dynamics on higher-order networks,
Nat. Rev. Phys. {\bf 6}, 468 (2024).

\bibitem{Higham2022}
D. J. Higham and H.-L. de Kergorlay,
Mean field analysis of hypergraph contagion models,
SIAM J. Appl. Math. {\bf 82}, 1987 (2022).

\bibitem{Battiston2021}
F. Battiston, G. Cencetti, I. Iacopini, V. Latora, M. Lucas, A. Patania, J.-G. Young, and G. Petri,
Networks beyond pairwise interactions: Structure and dynamics,
Phys. Rep. {\bf 874}, 1 (2020).

\bibitem{Boccaletti2023}
S. Boccaletti, P. De Lellis, C. I. del Genio, K. Alfaro-Bittner, R. Criado, S. Jalan, and M. Romance,
The structure and dynamics of networks with higher order interactions,
Phys. Rep. {\bf 1018}, 1 (2023).

\bibitem{qi_tensor_2017}
L. Qi and Z. Luo,
{\it Tensor Analysis: Spectral Theory and Special Tensors}
(SIAM, Philadelphia, 2017).

\bibitem{Carletti2020}
T. Carletti, F. Battiston, G. Cencetti, and D. Fanelli,
Random walks on hypergraphs,
Phys. Rev. E {\bf 101}, 022308 (2020).

\bibitem{traversa2023}
P. Traversa, G. F. de Arruda, and Y. Moreno,
From unbiased to maximal-entropy random walks on hypergraphs,
Phys. Rev. E {\bf 109}, 054309 (2024).

\bibitem{Arruda2021}
G. Ferraz de Arruda, M. Tizzani, and Y. Moreno,
Phase transitions and stability of dynamical processes on hypergraphs,
Commun. Phys. {\bf 4}, 24 (2021).

\bibitem{AMRS20}
R. Aguilar-Sanchez, J. A. Mendez-Bermudez, F. A. Rodrigues, and J. M. Sigarreta-Almira,
Topological versus spectral properties of random geometric graphs,
Phys. Rev. E {\bf 102}, 042306 (2020).

\bibitem{MAMRP15}
J. A. Mendez-Bermudez, A. Alcazar-Lopez, A. J. Martinez-Mendoza, F. A. Rodrigues, and T. K. DM. Peron,
Universality in the spectral and eigenfunction properties of random networks,
Phys. Rev. E {\bf 91}, 032122 (2015).

\bibitem{AMGM18}
L. Alonso, J. A. Mendez-Bermudez, A. Gonzalez-Melendrez, and Y. Moreno,
Weighted random-geometric and random-rectangular graphs: Spectral and eigenfunction properties of the adjacency matrix,
J. Complex Networks {\bf 6}, 753 (2018).

\bibitem{PM26}
K. Peralta-Martinez and J. A. Mendez-Bermudez,
Survival probability of random networks,
Complexities {\bf 2}, 27 (2026).

\bibitem{M04}
M. L. Metha,
\textit{ Random Matrices }
(Elsevier, Amsterdam, 2004).

\bibitem{PM23}
K. Peralta-Martinez and J. A. Mendez-Bermudez,
Directed random geometric graphs: structural and spectral properties,
J. Phys. Complex. {\bf 4}, 015002 (2023).

\bibitem{PMS25}
K. Peralta-Martinez, J. A. Mendez-Bermudez, and J. M. Sigarreta,
Hyperbolic random geometric graphs: Structural and spectral properties,
Phys. Rev. E {\bf 111}, 024309 (2025).

\bibitem{MAM26}
C. T. Martinez-Martinez, R. Aguilar-Sanchez, and J. A. Mendez-Bermudez,
On the distribution of topological and spectral indices on random graphs,
MATCH Commun. Math. Comput. Chem. {\bf 96}, 353 (2026).

\bibitem{OH07}
V. Oganesyan and D. A. Huse,
Localization of interacting fermions at high temperature,
Phys. Rev. B {\bf 75}, 155111 (2007).

\bibitem{ABGR13}
Y. Atas, E. Bogomolny, O. Giraud, and G. Roux,
Distribution of the ratio of consecutive level spacings in random matrix ensembles,
Phys. Rev. Lett. {\bf 110}, 084101 (2013).

\bibitem{SRP20}
L. S\'a, P. Ribeiro, and T. Prosen,
Complex spacing ratios: A signature of dissipative quantum chaos,
Phys. Rev. X {\bf 10}, 021019 (2020).

\bibitem{PRRCM20}
T. Peron, B. M. F. de Resende, F. A. Rodrigues, L. da F. Costa, and J. A. Mendez-Bermudez,
Spacing ratio characterization of the spectra of directed random networks,
Phys. Rev. E {\bf 102}, 062305 (2020).

\bibitem{S48}
C. E. Shannon,
A mathematical theory of communication,
Bell Syst. Tech. J {\bf 27}, 379 (1948).

\end{thebibliography}
\end{document}